\documentclass[aps,prl,twocolumn,10pt,psfig,superscriptaddress,longbibliography]{revtex4-2}
\usepackage{graphicx}
\usepackage{dcolumn}
\usepackage{bm}
\usepackage{amsmath}
\usepackage{lmodern}
\usepackage{color}
\usepackage{amssymb}
\usepackage{braket}
\usepackage{mathtools}
\usepackage{comment}
\usepackage[colorlinks=true,linkcolor=blue,urlcolor=blue,citecolor=blue]{hyperref}
\usepackage{siunitx}
\usepackage{ulem}

\begin{document}
\title{Optimal superconductivity in the Hubbard model with electron-phonon coupling}
\date{\today}
\author{Xiang-Ting Tan}
\affiliation{State Key Laboratory of Quantum Functional Materials, School of Physical Science and Technology, ShanghaiTech University, Shanghai 201210, China}

\author{Yi-Fan Jiang}
\email{jiangyf2@shanghaitech.edu.cn}
\affiliation{State Key Laboratory of Quantum Functional Materials, School of Physical Science and Technology, ShanghaiTech University, Shanghai 201210, China}

\author{Hong Yao}
\email{yaohong@tsinghua.edu.cn}
\affiliation{Chen-Ning Yang Institute for Advanced Study (YIAS), Tsinghua University, Beijing 100084, China}

\begin{abstract}
Whether electron-phonon coupling could play an indispensable role in inducing $d$-wave high-temperature superconductivity in hole-doped cuprates remains elusive. 
Employing state-of-the-art density-matrix renormalization group (DMRG) simulations, we systematically investigated the doped square lattice Hubbard model with the Su-Schrieffer-Heeger (SSH) electron-phonon coupling in both adiabatic ($\omega_D=0$) and anti-adiabatic ($\omega_D=\infty$) limits. We find that,  
in both the adiabatic and anti-adiabatic limits of the SSHH model, there is no evidence of 
SC in the ground state for $U=8t$ and doping $\delta=1/8$. 
Taken together with the positive results of realizing $d$-wave SC in the model with $\omega_D=5t$ and $U=8t$ for a range of $\lambda$, our analysis suggests an optimal intermediate-frequency window for robust $d$-wave SC. 
Our result highlights the importance of SSH phonons and the retardation effect in realizing $d$-wave SC in its interplay with the Hubbard interaction. 
\end{abstract}
\maketitle

Understanding the microscopic mechanism of high-temperature (high-$T_{\mathrm c}$) superconductivity in strongly correlated materials such as cuprates remains one of the central challenges in condensed matter physics \cite{Kivelson-Review2015,Anderson-2004,Fradkin2015,Fradkin_arxiv2025,Andrey_Annual_Review2012,Subir_RevModPhys2003}. For decades, the repulsive Hubbard model has served as the primary paradigm for capturing the essential physics of the high-$T_{\mathrm c}$ cuprates \cite{Anderson1987,Zhang1988,PALee-RMP2006,Scalapino-RMP2012,Dagotto1994}. However, extensive state-of-the-art numerical investigations have revealed a highly competitive low-energy landscape \cite{SimonsCollaboration2015,SimonsCollaboration2017,Arovas-ARCMP2022,MPQin2022ARCMP,Sorella-arXiv2021}. In the moderate $U\sim 8t$ regime with hole doping around $\delta=1/8$, the pure Hubbard model shows a strong tendency toward an insulating charge stripe phase rather than $d$-wave superconductivity (SC) \cite{white2003stripes,Ido2018,Boris2019,SimonsCollaboration2020,Huang2018,Jiang2020,Devereaux2025}, suggesting that the purely repulsive electronic interaction alone might be insufficient to account for the robust SC observed in experiments.
To overcome this limitation and stabilize $d$-wave pairing, various extended purely electronic mechanisms have been extensively explored, including incorporating the next-nearest-neighbor hopping $t'$ \cite{HongChen2019Science,White2021PNAS,DNSheng2023,Jiang2024hub}, NN density interaction~\cite{Peng2022,Xu2025asymmetry}, doping quantum spin liquids \cite{HongChen2021DopedJ1J2}, involving spatial modulation \cite{HongChen2022PNAS} and multi-band effect \cite{jiang2023density,yang2023recovery}. Although these ingredients can clearly enhance the tendency towards SC ordering, their effectiveness in the physically relevant hole-doping regime remains unsettled or highly debated \cite{Xu2024,Xu2024Pair,Jiang2025Hub}.

\begin{figure}[t]
    \centering
    \includegraphics[width = 0.45\textwidth]{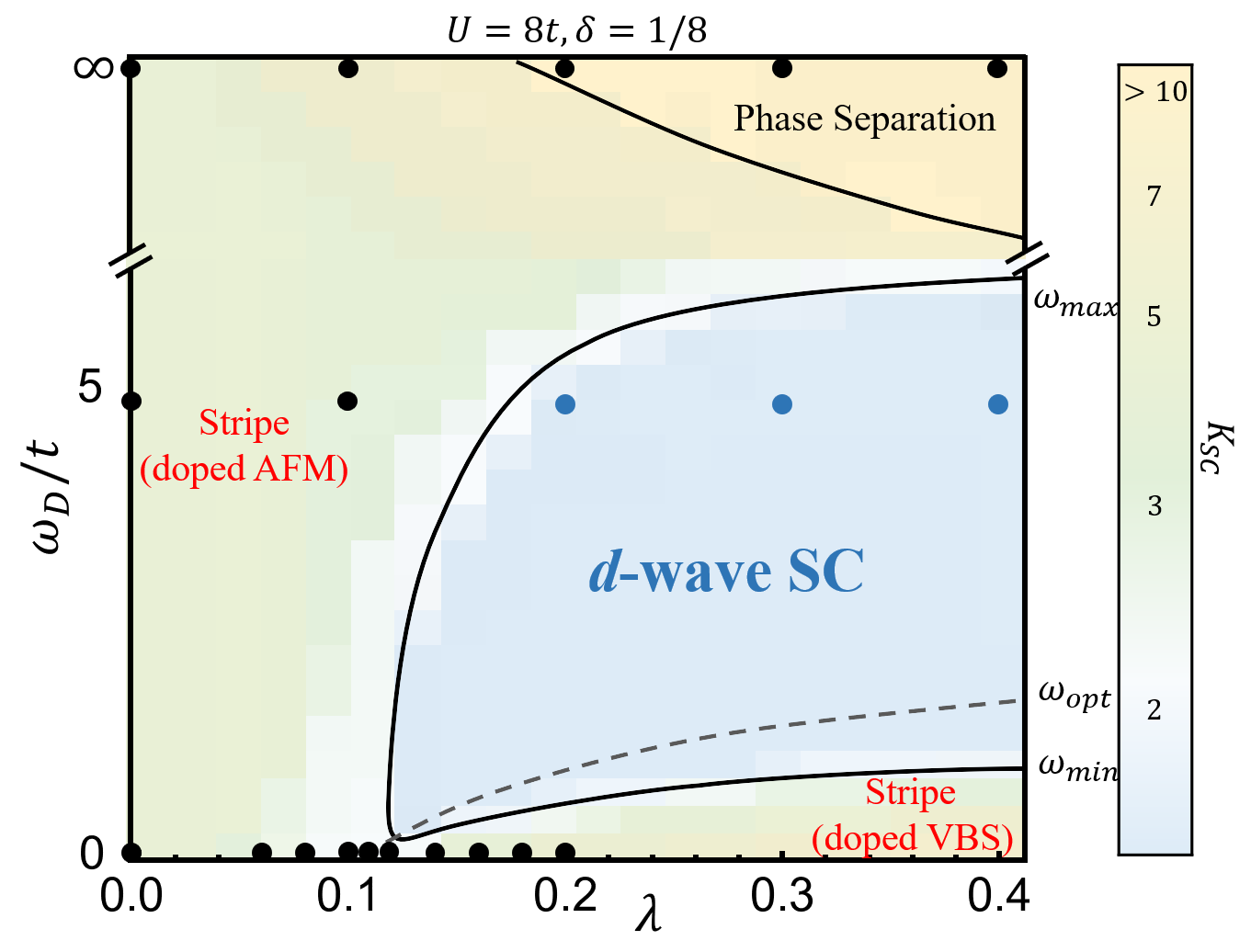}
    \caption{Schematic phase diagram of the doped SSH Hubbard model inferred from present DMRG results in the adiabatic and anti-adiabatic limit together with previous $\omega_D=5.0$ study \cite{Wang2025SciBull}. The background color represents the deduced Luttinger exponent $K_{sc}$ of the $d$-wave SC correlations. The robust quasi-long-range SC phase (blue dots, $K_{sc}<2$) emerges within an intermediate phonon frequency window. The dashed line denotes the half-filled AFM-VBS phase boundary obtained by DQMC calculation on the $U=8t$ models at half filling \cite{XCai2022PRB}.}
    \label{fig1:phasediagram}
\end{figure}

This ongoing challenge highlights the importance of incorporating additional physical degrees of freedom, among which electron-phonon coupling (EPC) has emerged as a promising cooperative ingredient for enhancing SC in strongly correlated systems~\cite{Shen_PMB2002,Reznik2006,gadermaier2010,Liu2016,Honerkamp2007Phonons,ZXShen2018,zixiang2019}. While the conventional Holstein-type EPC generally reinforces charge density wave (CDW) and $s$-wave SC instabilities \cite{Nowadnick2012,Johnston2013,Costa2020,hongyao2020Holstein,Huang2022,YangFan-PRL2025,Wang2020,WangYao-PRB2024-Hubbard-Holstein}, recent analytical and numerical advances have highlighted the distinctive role of Su-Schrieffer-Heeger (SSH) EPC, which couples directly to the electronic hopping integrals \cite{Heeger1988RMP,Hirsch1987,Sous2018LightBipolaron,Nocera2021Peierls,Weber2020SSH,Xing2021SSH,LiJohnston2023SSH,XunCai2021,Johnston-PRB2024,Cai2025PRBSC,Johnston-PRB2025,WangQianghua-PRB2024,Clay2020PRR,Reichman-PRB2025-Holstein+SSH,Costa2023SSH,Zhang2022BondBipolaron,Zhang2023Bipolaron,Cai2025QSL}. 
At half-filling, SSH phonons can drive a quantum phase transition from an antiferromagnetic (AFM) Mott insulator to a valence bond solid (VBS) phase \cite{XCai2022PRB,Scalettar2022PRB,Assaad2022PRB,Goetz2024SSH}. Strikingly, upon finite hole doping, the interplay between strong local repulsion and SSH coupling has been shown through DMRG simulations to effectively suppress charge stripes and stabilize robust quasi-long-range $d$-wave superconductivity \cite{Wang2025SciBull}. 

Despite these compelling advances, a key physical question remains largely unaddressed: \textit{What precise role does phonon dynamics play in establishing the $d$-wave SC state?} Previous numerical studies of the SSH-Hubbard model have primarily focused on relatively high phonon frequency ($\omega_D\sim5t$) \cite{Wang2025SciBull}. It is therefore essential to determine how SSH phonon dynamics tip the delicate balance among competing phases, and in particular, whether the retardation effect associated with finite-frequency phonons is crucial for stabilizing the $d$-wave SC.

To address this issue, we investigate the doped SSH-Hubbard model in both the adiabatic ($\omega_D\to 0$) and anti-adiabatic ($\omega_D\to \infty$) limits. Employing large-scale density-matrix renormalization group (DMRG) simulations \cite{White1992}, we show that the two extreme limits lead to qualitatively different failures of superconductivity. Combined with our previous finite-frequency study \cite{Wang2025SciBull}, these limiting cases yield the schematic phase diagram in Fig.~\ref{fig1:phasediagram}, where the background color encodes the deduced Luttinger exponent $K_{sc}$ of the $d$-wave SC correlations.
Fig.~\ref{fig1:phasediagram} suggests a striking non-monotonic evolution of the intertwined orders with phonon frequency and EPC strength.
Although moderate SSH EPC generally suppresses the long-range stripe order inherited from the pure Hubbard model \cite{white2003stripes,SimonsCollaboration2017,Ido2018,Boris2019,SimonsCollaboration2020,Huang2018,Jiang2020,Devereaux2025}, stripe order on the low-frequency side remains robust despite the enhanced pairing tendency that develops near the underlying AFM to stagger VBS transition of the half-filled model.
At finite phonon frequency, both VBS and stripe orders are substantially suppressed, and a robust quasi-long-range $d$-wave SC regime with $K_{sc}<2$ emerges in an intermediate frequency window at cuprate-relevant $\lambda\sim0.3$ \cite{Wang2025SciBull}.
Upon further increasing the phonon frequency, however, the SSH-phonon-induced interactions become increasingly instantaneous and eventually drive the system into the phase-separated state observed in the anti-adiabatic limit.
The evolution in Fig.~\ref{fig1:phasediagram} thus suggests that phonon dynamics is essential for dominant $d$-wave SC: the static limit leaves stripe order intact, whereas the instantaneous limit drives phase separation. Only the intermediate frequency can convert the EPC-enhanced pairing tendency into dominant $d$-wave SC.

{\it Model and methods}.---
We consider the SSH Hubbard model on the square lattice, governed by the Hamiltonian
\begin{eqnarray}
&&H=-t \sum_{\langle i j\rangle}\left(c_{i \sigma}^{\dagger} c_{j \sigma}+h.c.\right)
+U \sum_{i} n_{i \uparrow} n_{i \downarrow} \nonumber\\
 && ~+\sum_{\langle i j\rangle} \left( \frac{P_{i j}^{2}}{2 M}+\frac{K}{2} X_{i j}^{2} \right) +\alpha\sum_{\langle ij\rangle} X_{ij}\left(c_{i \sigma}^{\dagger} c_{j \sigma}+h.c.\right),~~
 \label{Eq1:SSHH}
\end{eqnarray}
where $\langle ij\rangle$ denotes nearest-neighbor (NN) bond, $c_{i\sigma}^\dagger$ creates an spin $\sigma$ = $\uparrow$/$\downarrow$ electron on site $i$, and $n_{i\sigma}=c^\dagger_{i\sigma}c_{i\sigma}$ is the electron number operator. $X_{ij}$ and $P_{ij}$ denote the displacement and momentum operators of the optical SSH phonon on NN bond $\langle ij\rangle$.
The SSH phonon frequency is $\omega_D = \sqrt{K/M}$, and the dimensionless EPC constant is defined as $\lambda = \alpha^2/(KW)$, with $W=8t$ being the bandwidth of the non-interacting fermions.
In this work, we set $t=1$ as the energy unit and focus on hole-doped SSH Hubbard models on  $L_y=4$ and $6$ cylinders with repulsive $U=8$ and $\lambda$ ranging from $0.0$ to $0.4$.

\begin{figure}
    \centering
    \includegraphics[width=1.0\linewidth]{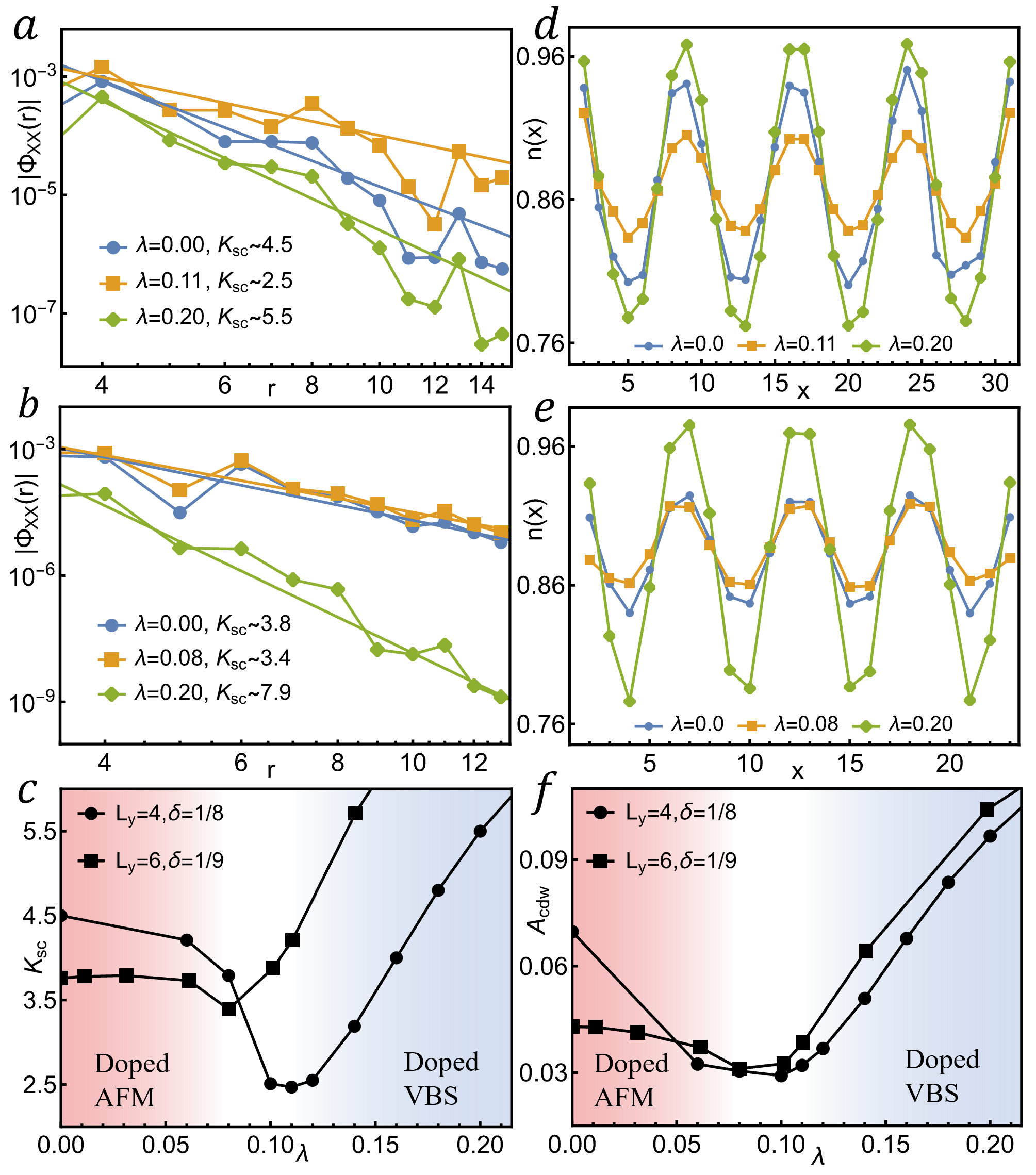}
    \caption{Evolution of the SC correlation and CDW profile with varying EPC strength $\lambda$. (a) The spatial decay of the pair-pair correlation function $\Phi_{XX}$ for models on $L_y=4$ cylinders and (b) on $L_y=6$ cylinders. (c) The Luttinger exponents $K_{sc}$ extracted from SC correlation for models with a series of $\lambda$ on both cylinders. (d) The corresponding charge density profile $n(x)$ for $L_y=4$ cylinders and (e) for $L_y=6$ cylinders; (f) The amplitude of CDW as a function of $\lambda$. The shaded backgrounds in (c) and (f) highlight the transition from AFM to VBS phase in undoped model. }
    \label{fig2:Sc_and_CDW_all}
\end{figure}

{\it The adiabatic limit.}---In the adiabatic limit ($\omega_D = 0$ line in Fig.~\ref{fig1:phasediagram}), the kinetic energy of phonon ${P_{i j}^{2}}/{2 M}$ becomes negligible. Consequently, the SSH Hubbard model in Eq.~\ref{Eq1:SSHH} reduces to an extended Hubbard model coupled to a static lattice displacement $\{X\}$:
\begin{eqnarray}
H_A(\{X\})=&&- \sum_{\langle i j\rangle} (t - \alpha X_{ij} ) \left(c_{i \sigma}^{\dagger}  c_{j \sigma}+h.c.\right) \nonumber \\
&&+U \sum_{i} n_{i \uparrow} n_{i \downarrow} + \frac{K}{2} \sum_{\langle i j\rangle} X_{i j}^{2} ,
\label{Eq2:HA}
\end{eqnarray}
where $K$ can be set to $K=1$ without loss of generality by rescaling $X_{ij}$. At half-filling, recent quantum Monte Carlo studies have demonstrated that the adiabatic SSH Hubbard model undergoes a quantum phase transition from an AFM phase to a staggered VBS phase at a critical EPC strength $\lambda_c\sim 0.11$ \cite{XCai2022PRB,Scalettar2022PRB}. 
To explore how such static EPC affects the finite-doped system, we employ large-scale DMRG calculation to determine the ground-state properties of $H_A(\{X\})$. 
The optimal static phonon configuration $\{X\}_{opt}$ is obtained through the self-consistency condition:
\begin{eqnarray}
 X_{ij} = - \frac{\alpha}{K} \sum_\sigma \langle c_{i \sigma}^{\dagger}  c_{j \sigma}+h.c. \rangle_{\{X\}} ,
 \label{eq3:self-consist}
\end{eqnarray}
which follows naturally from minimizing the ground-state energy 
via the Hellmann–Feynman theorem. To ensure reliable numerical results, we keep up to $m=34000$ states in each DMRG block to ensure a reasonable truncation error $\epsilon< 4\times10^{-5}$, and perform finite-truncation-error extrapolation for physical quantities. The numerical details are summarized in Supplemental Material (SM).

{\it Enhanced SC near the doped critical point.}---
The SC properties of the doped SSH Hubbard model are diagnosed by singlet pair-pair correlation functions along the $\hat{e}_x$ direction, defined as 
\begin{eqnarray}\label{Eq:SC}
    \Phi _{\alpha \beta}\left( r \right) =\left< \Delta _{\alpha,\hat{r}_0}^\dagger \Delta _{\beta,\hat{r}_0 + r \hat{e}_x} \right> ,
\end{eqnarray}
where $\hat{\Delta} _{\alpha, \hat{i}}^{\dagger} =\frac{1}{\sqrt{2}}\left( c_{\uparrow ,\hat{i} }^\dagger c_{\downarrow ,\hat{i} +\hat{e}_\alpha}^\dagger-c_{\downarrow ,\hat{i}}^\dagger c_{\uparrow ,\hat{i} + \hat{e}_\alpha}^\dagger \right)$ creates a spin-singlet pair on the $\alpha=X$ or $Y$ bond originating from site $\hat{i}$. The reference site $\hat{r}_0=(x_{0},y_{0})$ is chosen near $x_0\sim L_x/4$ to minimize boundary effects, and $r$ denotes the separation between the two bonds along $\hat{e}_x$. 

To connect with the quasi-long-range SC correlation observed in finite-frequency SSH Hubbard models, we extract the Luttinger exponent $K_{sc}$ by fitting the spatial decay of the SC correlations to a power-law function,
\begin{eqnarray}
    \Phi \sim r^{-K_{sc}} .
\end{eqnarray}
In a phase with true quasi-long-range SC order, we expect a small $K_{sc}<2$ corresponding to a divergent SC susceptibility $\chi_{sc}\sim T^{-(2-K_{sc})}$ at zero temperature. In contrast, in a phase without SC order, a much large $K_{sc}\gg 2$ is expected.

As depicted in Fig.\ref{fig2:Sc_and_CDW_all}(a) and (b), the spatial decay of SC correlations in the $L_y=4$, $\delta=1/8$ model and the $L_y=6$, $\delta=1/9$ model are highly sensitive to the EPC strength. The extracted exponents $K_{sc}$ exhibit a clear V-shape dependence on $\lambda$, as summarized in Fig.\ref{fig2:Sc_and_CDW_all}(c). For $L_y=4$ systems, the exponent reaches its global minimum at an optimal coupling $ \lambda_{opt} \sim 0.11$. Similarly, for the wider $L_y=6$ cylinder, the optimal SC occurs near $ \lambda_{opt} \sim 0.08$. These minima indicate that the pairing tendency is maximally amplified in the immediate vicinity of the undoped AFM-VBS transition point. 
Conversely, tuning the system away from this critical regime into either the doped AFM phase or the doped VBS phase suppresses the SC correlations.

The enhancement of SC near the transition point is intimately related to the suppression of charge order.  
To visualize such suppression, we measure the rung-average charge density, $n(x) = {1\over L_y}\sum_{y} \left< n_{x,y} \right>$, for both $L_y=4$ and $6$ models over the range $\lambda = 0.0$ to $0.2$. As shown in Fig.\ref{fig2:Sc_and_CDW_all}(d) and (e), the long-range charge stripes with $\lambda$-independent wavelength persist across this regime on both cylinders. However, the amplitude of the density oscillation $A_{cdw}$ changes substantially as $\lambda$ approaches the AFM-VBS critical regime. As shown in Fig.\ref{fig2:Sc_and_CDW_all}(f), the extracted $A_{cdw}$ mirrors the behavior of $K_{sc}$: starting from the pure Hubbard model, increasing EPC continuously suppresses $A_{cdw}$ until it reaches a global minimum around $\lambda \sim 0.1$, coincident with the optimal SC in Fig.\ref{fig2:Sc_and_CDW_all}(c). Beyond this critical window, the CDW amplitude rises sharply and eventually surpasses that of the pure Hubbard model once the system moves deep into the doped VBS regime.

The coincidence between optimal SC correlations and suppressed CDW around the $\lambda_{opt}\sim \lambda_c$ regime implies that enhanced spin and bond fluctuations close to the EPC-induced quantum transition point play a crucial role in weakening stripe order and promoting SC ordering tendency around $\lambda_c$.
However, the first order nature of the AFM-VBS transition severely restricts these quantum fluctuations. Consequently, upon doping, the long-range stripe order inherited from the pure Hubbard model is not fully melted, precluding the emergence of dominant quasi-long-range SC order.
This behavior contrasts sharply with the phase diagram of finite-frequency SSH Hubbard models ($\omega_D=5$ line in Fig.~\ref{fig1:phasediagram}), where the long-range stripes is eventually suppressed at moderate EPC $\lambda\sim 0.3$ and true quasi-long-range $d$-wave SC correlations emerge \cite{Wang2025SciBull}.

\begin{figure}
    \centering
    \includegraphics[width=1.0\linewidth]{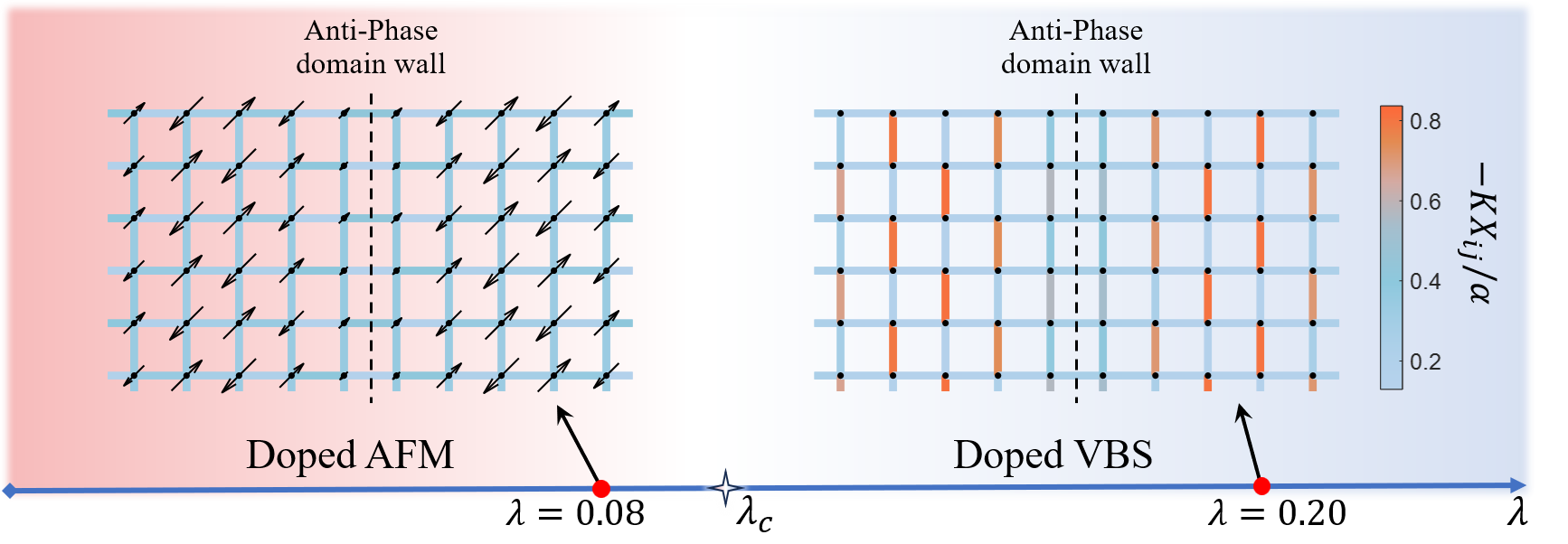}
    \caption{Real-space configurations of the spin and optimized bonds in the doped AFM phase ($\lambda = 0.08$) and the doped VBS phase ($\lambda = 0.20$) on $L_x = 24$ and $L_y = 6$ cylinder. The spin pattern $\langle S^z \rangle$ is visualized by the length of the black arrows, and the bond configuration $\langle B_{ij} \rangle$ is mapped to the color scale. The shaded background indicates the AFM and VBS phases of the undoped model, with $\lambda_c$ marks the undoped AFM-VBS transition point.}
    \label{fig3:bond_Sz}
\end{figure}

{\it Optimized phonon configurations.}--- To get comprehensive understanding about the role of spin and bond order in enhancing SC correlations in the doped SSH Hubbard model, we investigate the VBS and spin properties of the adiabatic models with both weak and strong EPC.

In the weak EPC regime, i.e. doped AFM phase, the local spin density profile $\langle S_{(x,y)}^z\rangle$ is characterized by AFM stripes with anti-phase domain walls across the hole-rich regions as shown in Fig.~\ref{fig3:bond_Sz}, consistent with previous DMRG results in hole-doped pure Hubbard models \cite{HongChen2019Science,Jiang2020,Huang2018}. 
The VBS pattern, diagnosed by the bond operator $B_{ij}=\sum_{\sigma}\langle c_{i \sigma}^{\dagger}  c_{j \sigma}+h.c. \rangle$, remains nearly uniform in this regime, representing an effectively renormalization of the hopping integral $t \rightarrow (1+8\lambda B_{ij})t$, according to Eq.~\ref{eq3:self-consist}.

Upon crossing the critical EPC threshold $\lambda_c$, both the spin pattern and lattice displacement undergo a drastic spatial reconstruction. As illustrated in the right part of Fig.~\ref{fig3:bond_Sz}, a pronounced spatial modulation of $B_{ij}$ emerges in the doped VBS phases. Within the hole-rich regions, the bond distribution $B_{ij}$ remains relatively homogeneous, maintaining a locally metallic environment that facilitates hole delocalization. In stark contrast, in the regions with low hole density the system develops a robust staggered VBS pattern with ordering vector $(\pi,\pi)$, reminiscent of the valence bond pattern of the undoped VBS phase.
Crucially, we find that adjacent $(\pi,\pi)$-VBS domains are also separated by antiphase domain walls pinned precisely at the hole stripes, revealing that the $(\pi,\pi)$-momentum VBS is intertwined with charge stripes in the same manner as the $(\pi,\pi)$-momentum spin AFM order. Similar to the undoped VBS phase, the local spin density remains vanishing in doped phase and the spin-spin correlation exhibits exponential decay $\langle S^z_{i} S^z_{i+r}\rangle \sim e^{-r/\xi_s}$ with short correlation lengths $\xi_s\sim1$ (See SM for details). 

These dramatic changes in the spin and VBS patterns further suggest that the spatial fluctuations generated by the close competition between these intertwined phases are insufficient to destroy the long-range charge stripes, partially due to the first-order nature of the transition and the absence of phonon dynamics. 
The persistence of long-range charge order demonstrates that merely tuning EPC in adiabatic model cannot realize robust SC ordering; instead, dynamical fluctuations are strictly required. 
In the previously studied finite-frequency case at half-filling, dynamical phonons further suppressed the VBS pattern, shifting the AFM to VBS transition point to higher EPC threshold. Combined with that result, the present adiabatic analysis suggests that, in the doped case, the stripe phase intertwined with staggered VBS maybe be avoid in the moderate EPC regime ($\lambda\sim 0.3$). Once the stripes in the doped AFM phase are sufficiently suppressed, robust $d$-wave SC can emerge in the finite-frequency window of the phase diagram highlighted schematically in Fig.~\ref{fig1:phasediagram} \cite{Wang2025SciBull}.

\begin{figure}
    \centering
    \includegraphics[width=1.0\linewidth]{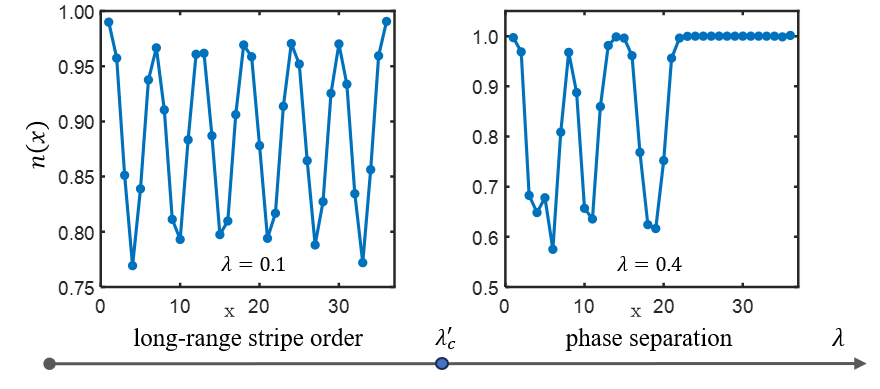}
    \caption{Onset of macroscopic phase separation in the AA limit. The panels illustrate the rung-averaged charge density 
    $n(x)$ on the $L_y=6$ cylinder. At small EPC of $\lambda=0.1$ (left), the system exhibits a long-range stripe order. As EPC increases to $\lambda=0.4$ (right), the stripe order collapses and the system phase-separates into half-filled regions and hole-rich regions. The bottom schematic indicates the phase transition at the critical threshold $\lambda_c'\sim 0.2$.}
    \label{fig4:AA_6leg}
\end{figure}

{\it The anti-adiabatic limit.}---We now turn to the anti-adiabatic (AA) limit ($\omega_D \to \infty$ line in Fig.~\ref{fig1:phasediagram}) of the SSH Hubbard model to examine the role of phonon dynamics. In this limit, the optical phonons act instantaneously and can be integrated out, reducing the SSH Hubbard model to an effective electronic Hamiltonian:
\begin{eqnarray}
&& H_{\mathrm{AA}} = -t \sum_{\langle i j\rangle}\left(c_{i \sigma}^{\dagger} c_{j \sigma}+\mathrm{H}.c.\right)
    +U \sum_{i} n_{i \uparrow} n_{i \downarrow} \nonumber \\
&&~~+J \sum_{\langle i j\rangle}\Bigg[ \mathbf{S}_{i} \cdot \mathbf{S}_{j} +\frac{1}{4} n_i n_j -\frac{1}{2} \left(\Delta_i^\dagger \Delta_j +h.c.\right)  \Bigg],
\end{eqnarray}
where $\Delta_i^\dagger = c^\dagger_{i\uparrow} c^\dagger_{i\downarrow}$ is the on-site pair creation operator. The main consequence of SSH EPC in this limit is the generation of strong instantaneous effective interactions, including the NN spin-exchange interaction $J=2\alpha^2/K$ and the NN hoping of the on-site Cooper pair with amplitude $J/2$, which could potentially induce $s$-wave and $d$-wave SC in doped models. Here we consider the $L_y=6$ models with $J$ up to $6.4$, corresponding to a EPC strength $\lambda=0.4$. 

In the weak EPC regime ($\lambda\le0.1$), the underlying physic remains governed by the pure Hubbard model. Consequently, the ground state is dominated by the insulating long-range charge stripe phase \cite{HongChen2019Science,Jiang2020}. As shown in Fig.~\ref{fig4:AA_6leg}, the charge density profile retains a robust stripe pattern accompanied by AFM spin stripes with anti-phase domain walls at the hole-rich rungs. VBS order remains heavily suppressed, and the $d$-wave SC correlations decays rapidly, corresponding to a large exponent $K_{sc}>10$, or to a short correlation length that further shrinks as $\lambda$ increases. Details of VBS and spin properties are provided in SM.

However, a qualitatively different behavior emerges in the moderate EPC regime $\lambda=0.2-0.4$. Distinct from the doped VBS physics in the adiabatic limit, the instantaneous bond phonons strongly enhance the spin-exchange interaction that overwhelms the kinetic energy of the doped holes. In order to minimize the local energy associated with this strong exchange, the doped holes tends to cluster rather than condensing into a uniform SC state. As illustrated in the right panel of Fig.~\ref{fig4:AA_6leg}, this clustering leads to macroscopic phase separation, separating the system into hole-rich metallic parts and half-filled Mott-insulating regions. Such phase separation completely destroy the potential quasi-long-range SC phase coherence (see SM for details), highlighting the indispensable role of dynamical retardation at finite-frequency phonon.

{\it Discussion.}--- 
In summary, our comprehensive numerical study of the SSH-Hubbard model across two phonon frequency limits reveals that SSH-type EPC can fundamentally reshape the insulating charge stripes of the pure Hubbard model. Yet simply incorporating SSH EPC is insufficient to establish a SC phase. Together with our previous finite-frequency results \cite{Wang2025SciBull}, the present limit-case analysis yeilds a unified picture summarized in Fig.~\ref{fig1:phasediagram}: the putative SC regime appears only in an intermediate frequency window in the vicinity of the half-filled AFM/VBS boundary, and is eliminated in opposite ways at the two frequency extremes.
In the adiabatic limit, where the lattice displacement is essentially static, EPC enhances $d$-wave pairing tendencies near the AFM-VBS quantum transition point but fails to establish true quasi-long-range SC phase coherence. Conversely, in the anti-adiabatic limit, phonons respond instantaneously to the electron motion, generating a strong effective interaction that inevitably drive macroscopic phase separation.
In the intermediate regime, finite-frequency phonons provide the crucial dynamical retardation to avoid both pitfalls. The lattice dynamics introduce additional fluctuations that melt competing static stripes, while the retarded lattice response prevents macroscopic hole clustering induced by instantaneous phonon.

A particularly revealing perspective emerges when we consider the evolution of the system at fixed moderate EPC strength. As sketched in the phase diagram in Fig~\ref{fig1:phasediagram}, our findings imply a non-monotonic dome-like dependence of the $d$-wave pairing strength on $\omega_D$. 
For relatively small $\omega_D$, the pairing strength increases with $\omega_D$, a trend that qualitatively follows to the normal isotope effect predicted by standard BCS theory ($T_c \propto M^{-1/2}$). However, once $\omega_D$ exceeds the optimal value $\omega_{opt}$, the trend would reverse: the pairing strength decreases with increasing $\omega_D$, giving rise to a pronounced anomalous (anti-) isotope effect that is entirely distinct from BCS expectations. Most strikingly, if the system lies near the top of the dome at optimal frequency $\omega_D=\omega_{opt}$, a slight modification in $\omega_D$ induced by isotope substitution would then yield an almost vanishing change in pairing strength. This naturely captures the strongly suppressed isotope effect observed near optimal doping in cuprate superconductors \cite{Batlogg1987Isotope,Morris1988SmallIsotope,Kamiya2014Isotope}, while the two flanks of the dome  provide a simple account for the normal and anomalous isotope effects frequently reported in the underdoped regime \cite{Zhao2001ReviewIsotope,tallon2005,WangQianghua-PRB2024-Anomalous_isotope_effect}.

From a broader perspective, our results underscore that the dynamical nature of the phonons is not merely a quantitative correction, but a qualitative necessity for stabilizing the SC phase. Extending this framework to other strongly correlated platforms, such as nickelates or Kagome metals where both strong correlation and substantial electron-lattice coupling are present, is a promising direction for future work.

{\it Acknowledgment.}---We would like to thank Hao-Xin Wang for early collaborations and Steve Kivelson for helpful discussions. This work is supported in part by the National Key R$\&$D Program of China under Grants No. 2022YFA1402703 (Y.-F.J.), NSFC under Grant No. 12347107 (Y.-F.J. and H.Y.), and 12574160 (Y.-F.J.). H.Y. acknowledges the support in part by the New Cornerstone Science Foundation through the Xplorer Prize.

\bibliography{SSHH-bib}

\newpage

\begin{widetext}

\renewcommand{\theequation}{S\arabic{equation}}
\setcounter{equation}{0}
\renewcommand{\thefigure}{S\arabic{figure}}
\setcounter{figure}{0}
\renewcommand{\thetable}{S\arabic{table}}
\setcounter{table}{0}

\section{Supplemental Material}

\subsection{Numerical details}
In our DMRG calculations for models on $L_y=4$ cylinders, we keep $m=10000$ states in each DMRG block and obtain a small truncation error $\epsilon<8.0\times10^{-6}$. For the wider $L_y=6$ systems,  we keep up to $m=34000$ states to ensure a reasonable accuracy, with truncation errors below $\epsilon<4.0\times10^{-5}$. The self-consistent procedure for the static phonon configuration is iterated until both the optimized bond configuration and the measured observables are well converged.

\begin{figure}[h]
    \centering
    \includegraphics[width=0.95\linewidth]{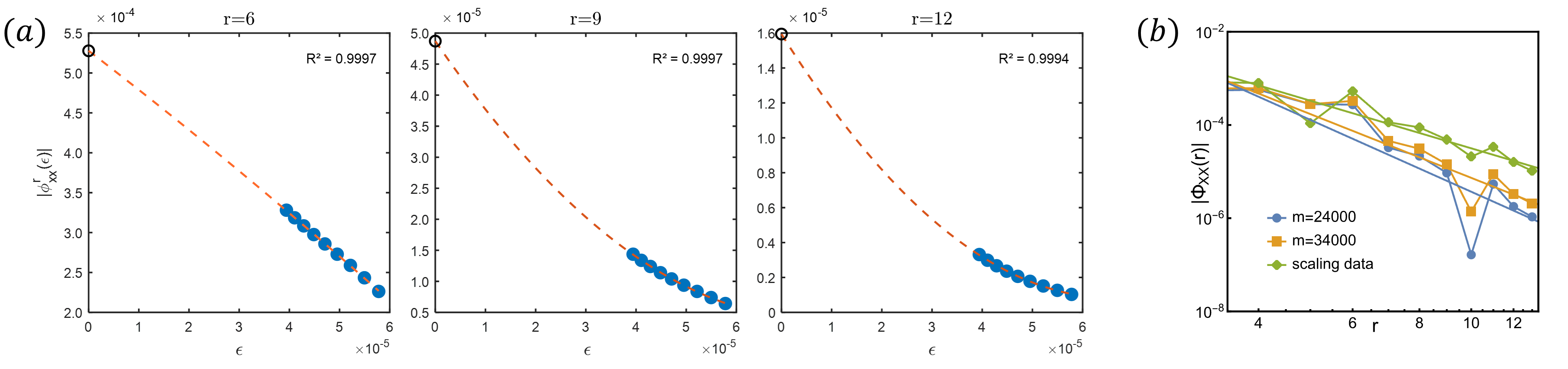}
    \caption{The finite truncation error extrapolation of SC correlation for $\lambda=0.08$ model on $L_y=6$ cylinders in the adiabatic limit. (a) Finite truncation error extrapolation of selected example data points using the quadratic function $O(\epsilon) = O_0+a_1\epsilon+a_2\epsilon^2$. (b) The SC correlation function $\Phi_{XX}(r)$ evaluated at $m=24000$ and $m=34000$, together with that obtained by truncation error scaling. }
    \label{fig:scaling}
\end{figure}

To further improve the accuracy of the results on the $L_y=6$ cylinders, we perform finite-truncation-error extrapolation for physical quantities measured with $m=18000$ to $34000$ kept states. For a given observable $O(\epsilon)$, where $\epsilon$ denotes the truncation error, we fit the data using a quadratic polynomial $O(\epsilon) = O_0+a_1\epsilon+a_2\epsilon^2$ and take $O_0$ as the extrapolated value in the zero-truncation-error limit $\epsilon\to 0$. 
For the pair-pair correlation function $\Phi(r)$, the extrapolation is performed independently at each spatial separation $r$. A representative example is shown in Fig.~\ref{fig:scaling} for the $\lambda=0.08$ model on the $L_y=6$ cylinder. Fig.~\ref{fig:scaling}(a) presents the extrapolation of $\Phi_{XX}(r,\epsilon)$ for several selected distances $r$ as functions of $\epsilon$, where we find that the data at each $r$ are well described by the quadratic function above. Fig.~\ref{fig:scaling}(b) further compares the resulting SC correlation function $\Phi_{XX}(r)$ obtained at finite bond dimensions $m=24000$ and $m=34000$ with the fully extrapolated one. We find that the extrapolated curve closely follows the largest-$m$ result while providing a systematically improved estimate of the long-distance behavior.

\subsection{More results in the adiabatic limit}
For the models in the adiabatic limit, in addition to the SC and charge properties discussed in the main text, the spin sector also exhibits a clear evolution across the doped AFM and doped VBS regimes. Here we focus on the $L_y=6$ cylinders and provide more details of the corresponding spin properties.
The spin density profile $\langle S^z_{(x,y)} \rangle (-1)^{x+y}$ for the $\lambda=0.08$ and $\lambda=0.20$ models are shown in Fig.~\ref{fig:spin_properties}(a), where the factor $(-1)^{x+y}$ removes the AFM background. 
In the doped AFM regime at $\lambda=0.08$, due to the strong spin ordering tendency and the low convergency of DMRG simulation on the wider systems, the local spin density does not converge to zero even at the largest bond dimension we tried. Therefore, the spin structure can be directly inferred from the profile of residual spin-density, where we can find a clear modulation of spin texture intertwined with the charge stripes as shown in Fig.~\ref{fig:spin_properties}(a).
In contrast, for the $\lambda=0.20$ model in the doped VBS regime, the local spin density is strongly suppressed. As the bond dimension increases, $\langle S^z_{(x,y)} \rangle$ quickly converges to zero, indicating the absence of robust static spin order.

\begin{figure}[h]
    \centering
    \includegraphics[width=0.85\linewidth]{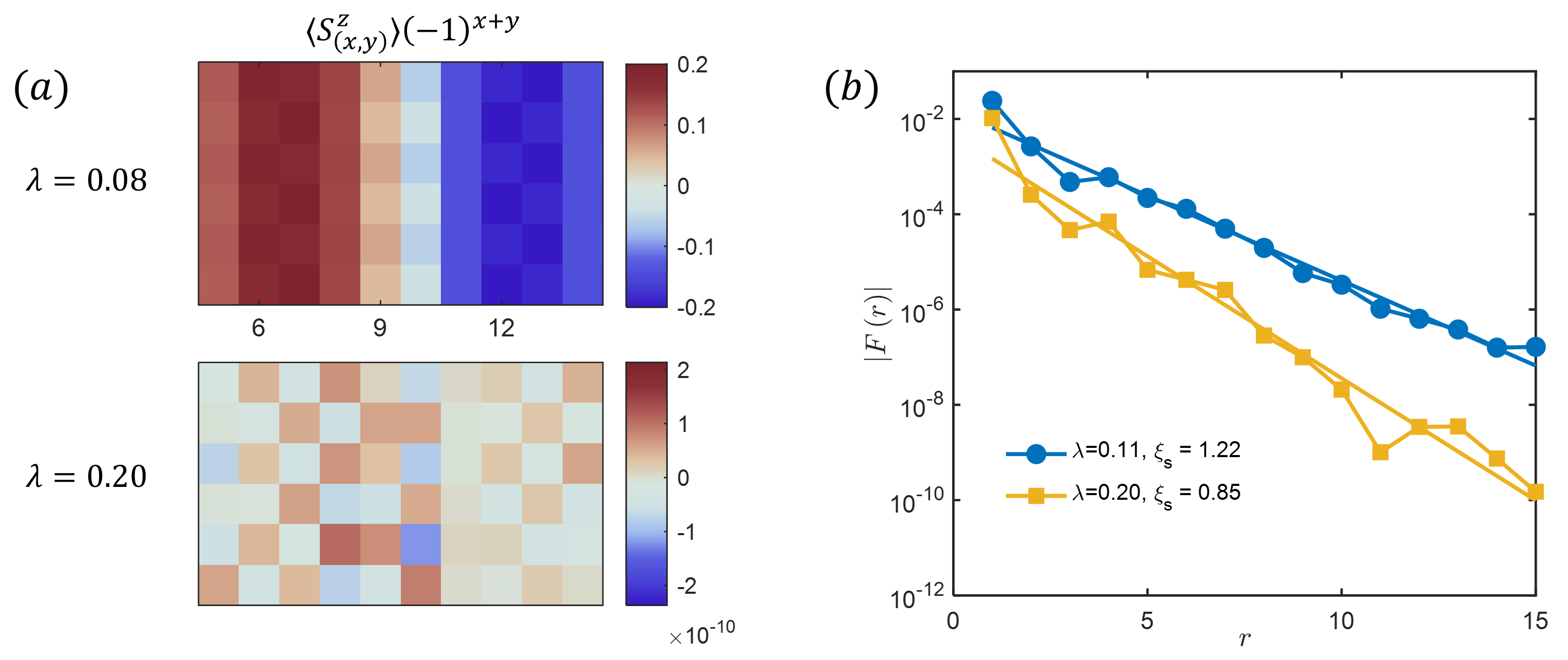}
    \caption{(a) The spin density profile $\braket{S^z_{(x,y)}}(-1)^{(x+y)}$ for the $\lambda=0.08$ and $\lambda=0.20$ models. (b) The spin-spin correlation function $F(r)$ fitted by $F(r) \propto e^{-r/\xi_s}$ for $\lambda=0.11$ and $\lambda=0.20$ models on $L_y=6$ cylinder in the adiabatic limit.}
    \label{fig:spin_properties}
\end{figure}
To further quantify the spin fluctuations, we measure the spin-spin correlation function $F(r)=\frac{1}{L_y}\sum_y \langle \mathbf{S}_{x_0,y}\cdot\mathbf{S}_{x_0+r,y}\rangle$ for the doped VBS cases on $L_y=6$ cylinders. 
As illustrated in Fig.~\ref{fig:spin_properties}(b), the data are well fitted by an exponential function $F(r)\propto e^{-r/\xi_s}$, from which we extract short spin correlation lengths $\xi_s=1.22$ for $\lambda=0.11$ and $\xi_s=0.85$ for $\lambda=0.20$.

\subsection{VBS, spin and SC properties in the AA limit}
As discussed in the main text, the model in the AA limit exhibits qualitatively different physics from the adiabatic case. While the adiabatic limit preserves stripe order and enhances pairing tendencies near the AFM-VBS transition, the AA limit with moderate EPC strength ($\lambda \geq 0.2$) drives the system into macroscopic phase separation, completely destroying the quasi-long-range SC phase. 
Here, we provide additional evidence for this conclusion by examining the real-space bond configuration, spin correlations, and SC correlations on $L_y=6$ cylinders.

\begin{figure}[h]
    \centering
    \includegraphics[width=0.9\linewidth]{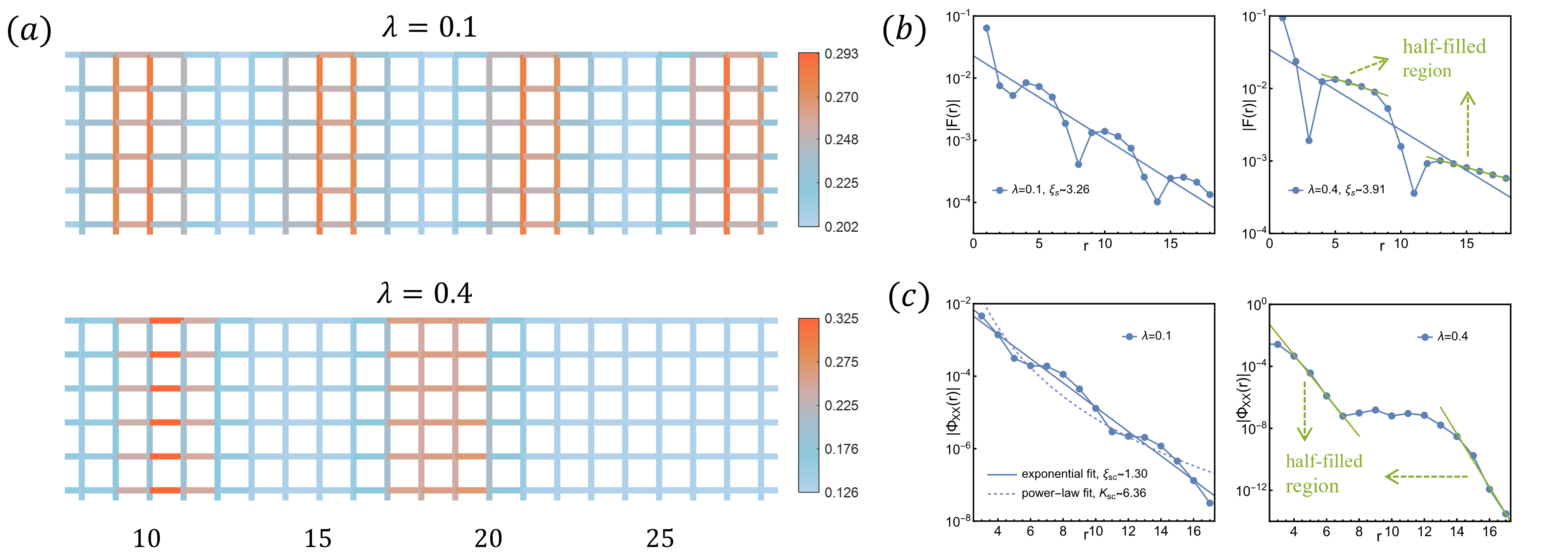}
    \caption{(a) Real-space configurations of the optimized bonds for $\lambda=0.1$ and $\lambda=0.4$ on the $L_y=6$ cylinder in the anti-adiabatic (AA) limit. (b) The spin-spin correlation function $|F(r)|$ fitted by an exponential function. The reference point is chosen as $x_0=8$. (c) The SC correlation function $|\Phi_{XX}(r)|$. The left panel shows the data for $\lambda=0.1$ fitted by both an exponential function (solid line) and a power-law function (dashed line), while the right panel displays the data for $\lambda=0.4$.  The green lines highlight the distinct decay behaviors of both the spin and SC correlations within the half-filled region for the phase-separated case of $\lambda=0.4$.}
    \label{fig:AA-all}
\end{figure}

Fig.~\ref{fig:AA-all}(a) shows the optimized bond configuration for $\lambda=0.1$ and $\lambda=0.4$ models in the AA limit. In the weak EPC region, e.g. $\lambda=0.1$, the bond pattern exhibits a clear spatial modulation, consistent with the charge stripes shown in the left panel of Fig.~\ref{fig4:AA_6leg}. However, as the EPC increases to $\lambda=0.4$, the system macroscopically phase-separates into hole-rich and half-filled regions, leading to a dramatic reconstruction of the bond configuration. In the half-filled region, the bond distributions is almost uniform, corresponding to a vanishing VBS order. While in the hole-rich region, column VBS pattern emerges. 

This phase separation also leaves a pronounced signature on the magnetic properties, as evidenced by the spin-spin correlation function $F(r)$ in Fig.\ref{fig:AA-all}(b).
For $\lambda=0.1$, the spin correlations decay exponentially with a moderate correlation length $\xi_s\sim3.26$. While for $\lambda=0.4$, the spin correlation exhibits highly inhomogeneous decay behaviors. In the hole-rich region, magnetic correlations are rapidly washed out by the doped holes. In sharp contrast, the spin correlations decay extremely slowly in the half-filled region, reflecting the strong antiferromagnetic (AFM) nature of the undoped Mott insulating state. Due to this severe spatial inhomogeneity, a global exponential fit for $\lambda=0.4$ case is physically ill-defined.

Finally, we demonstrate that pair correlations are completely suppressed in the AA limit. As shown in the left panel of Fig.\ref{fig:AA-all}(c), the SC correlation in the stripe phase with $\lambda= 0.1$ decays exponentially, $\Phi(r)\sim e^{-r/\xi_{sc}}$, with a short correlation length $\xi_{sc}\sim 1.3$. The same data are also fitted by a power-law function, yielding a large  Luttinger exponent $K_{sc}\sim 6.4$. In the regime $\lambda\geq 0.2$, the SC correlations become more short-ranged, with $\xi_{sc}<1$, or equivalently are described by very large power-law exponents $K_{sc}\gtrsim 10$. More specifically, in the phase separation case, the SC correlation also reveals separate regions with different decay tendency due to the hole-density redistribution. For example, in the $\lambda=0.4$ model, the SC correlation obviously has a rapid decay in the half-filled region, as shown in the right panel of Fig.\ref{fig:AA-all}(c). 

\end{widetext}

\end{document}